\documentclass[11pt]{article}

\usepackage[T1]{fontenc}
\usepackage[utf8]{inputenc}
\usepackage{lmodern}
\usepackage{geometry}
\usepackage{mathrsfs}
\usepackage{cite}
\usepackage{comment}
\usepackage{breqn}
\usepackage{amsmath,amssymb}
\usepackage{color}
\usepackage{graphicx}
\usepackage[
    colorlinks=true,
    linkcolor=blue,
    citecolor=blue,
    urlcolor=blue
]{hyperref}
\usepackage{comment}
\usepackage{mathtools}
\usepackage{amsfonts}
\usepackage{microtype}
\usepackage{authblk}
\usepackage{abstract}

\title{Classical Soft-logarithmic Coefficients from Superrotation Charges at Timelike Infinity}
\author{T.H. Nadai}

\date{}
\begin{document}

\maketitle

\begin{abstract}
    Using a classical point particle description, we extract logarithmic coefficients from the standard definition of diffeomorphism charges for the superrotation vector field over timelike infinity~\cite{Choi:2024ajz}. Introducing a particle dependent proper time cutoff reproduces the known first and second logarithmic contributions of hard particles to the soft theorems, as well as conjectured results for $n\geq3$, after excluding drag and polynomials in the graviton direction four vector. We investigate the sensitivity of these results to the cutoff prescription and discuss its physical motivation. A first-principles derivation of the prescription remains open.
\end{abstract}

\section{Introduction}

The infrared triangle relates three distinct low energy phenomena for gauge theories and gravity: (i) soft emission in quantum field theory, (ii) memory effects and memory tails, and (iii) large gauge transformations (generally called \textit{asymptotic symmetries} in the context of gravity). At leading order, there has been substantial progress in our understanding of this equivalence~\cite{Strominger_2014,strominger2014gravitationalmemorybmssupertranslations,campiglia2015asymptoticsymmetriesqedweinbergs,campiglia2018asymptoticchargesmasslessqed,he2016newsymmetriesmasslessqed,kapec2015newsymmetriesqed,Campiglia:2015kxa}, and, more recently, logarithmic terms in the soft expansion have been uncovered and related to late time memory tails~\cite{sahoo2019classicalquantumresultslogarithmic,saha2020proofclassicalsoftgraviton,sahoo2020classicalsubsubleadingsoftphoton,laddha2018logarithmictermssoftexpansion,krishna2023universalityloopcorrectedsoft} through classical soft theorems in four dimensional scattering. For a review, see~\cite{sen2025gravitationalwavetailssoft}.

The $n$th logarithmic term in the soft-log expansion has the characteristic $\omega$ dependency:
\begin{equation}
    \omega^{n-1}(\ln\omega)^{n},
\end{equation}
where $n=0$ reproduces the leading Weinberg pole. The classical contributions of the $n=1$ and $n=2$ terms have been computed by analyzing the memory tails at null infinity~\cite{saha2020proofclassicalsoftgraviton,sahoo2020classicalsubsubleadingsoftphoton} and extracting the coefficients of
\begin{equation}
    \frac{(\ln |u|)^{n-1}}{r u^{n}}
\end{equation}
from the expansion of the trace reversed metric. More recently, the entire tower has been derived in the Newtonian limit in~\cite{karan2026allordersclassicalsoftgraviton} and at subleading post-Newtonian order in~\cite{Karan:2026wyw}, while independent derivations of the classical logarithmic soft
graviton theorem at $n=1$ using asymptotic matching conditions have recently been presented in~\cite{boschetti2026asymptoticproofclassicallog,
compère2026gravitationalmultipolesantipodalmatching}. Further extensions to all orders for relativistic velocities have been conjectured in~\cite{karan2026allordersclassicalsoftgraviton,sahoo2020classicalsubsubleadingsoftphoton,alessio2024logarithmicsofttheoremssoft}.

All of the coefficients obtained depend only on the outgoing and incoming momenta of particles and are independent of the details of the scattering, which strongly suggests a symmetry interpretation coming from the third corner of the infrared triangle~\cite{agrawal2025logarithmicsoftgravitontheorems,choi2024asymptoticsymmetrieslogarithmicsoft,geiller2024symmetriesgravitationalscatteringabsence}. In~\cite{Choi:2024ajz}, Choi, Laddha and Puhm have demonstrated from first principles the equivalences between the three corners of the infrared triangle at first logarithmic order by using a massive field to construct the soft and hard logarithmic charge operators and commuting them with the $S$ matrix between \textit{in} and \textit{out} states. Recently, these results have been extended to massless fields~\cite{choi2026exactinfraredtrianglegravity}.

In this paper, we use point particles rather than fields and assume their late time trajectories follow the ansatz~\eqref{trajectory}. We compute the superrotation hard charge by using the standard expression for diffeomorphism charges at timelike infinity~\cite{Choi:2024ajz}
\begin{equation}
    \label{ChargeDefinition}
    Q_H[\tilde Y] = \int_{\mathcal H_\tau} \tau^3 T_{\tau i}\tilde Y^i d^3y,
\end{equation}
where $\tilde Y$ is a superrotation vector at timelike infinity and $T_{\tau i}$ is the $\tau i$ component of the energy momentum tensor. The hard charge captures the contributions of massive particles and in this letter we do not track contributions of massless matter nor do we compute the soft charge at null infinity.

We argue that, under the trajectory ansatz, the non-linear energy momentum tensor should not contribute to the charges related to soft-logs. Using the leading log contribution of $T_{\mu\nu}^{matt}$, we are led to an expansion in $(\ln\sigma_a)^n/\sigma_a^{n-1}$, where $\sigma_a=\sigma_a(\tau)$ represents each particle's proper time parametrized in terms of the global hyperbolic time $\tau$. In~\cite{Choi:2024ajz}, the first term of this expansion was computed and related to the soft theorems. The $n=1$ term is logarithmically divergent for $\tau\rightarrow\infty$, so the group used a regulator $\Lambda^{-1}=\tau$. Here we show that if, instead of regulating the global hyperbolic time, we apply a prescription for each particle's proper time $\sigma_a$ individually, we reproduce the established results for $n=1$ and $n=2$~\cite{saha2020proofclassicalsoftgraviton,sahoo2020classicalsubsubleadingsoftphoton}, as well as expected results for the hard contributions based on conjectures for $n\geq3$\cite{sahoo2020classicalsubsubleadingsoftphoton}. The `expected terms' are the coefficients of the classical soft theorem that are not multiplied by the \textit{drag term}:
\[K_{drag}^{cl}\sim\sum_{a}^N p_a \cdot q\]
nor are polynomials in the graviton direction $q^\mu$~\cite{choi2026longrangeinteractionscelestialcft}.

The regulator prescription is not derived here, and a full first-principles analysis is needed to justify this, but that lies outside the scope of this letter.

This paper is organized as follows: Section~\ref{secSetup} introduces our setup and the superrotation vector field we use to compute~\eqref{ChargeDefinition}. Section~\ref{secHC} derives a polyhomogeneous expansion from~\eqref{ChargeDefinition} using the leading log matter contribution and compares it with the soft coefficients after imposing the regulator prescription. We finish with a discussion of the regulator prescription in Section~\ref{secDisc}.

\section{Setup and Assumptions}
\label{secSetup}
We consider a scattering event with $M$ incoming particles of asymptotic momenta $p^{\prime}_a$ and $N$ outgoing particles of asymptotic momenta $p_a$, all of which are normalized as $(p_a)^2 = -m_a^2$.  We assume that the only long range interaction between the particles is gravity. In this paper, Latin indices $i,j$ range from 1 to 3, while Greek indices range from 0 to 3. Contractions with the Minkowski metric, $\eta$, are expressed with a dot `$\cdot$', and we use the mostly plus convention.

Further assumptions and conventions we make in this paper are:
\begin{itemize} 
    \item We use hyperbolic variables, which are related to the usual Cartesian coordinates $x^\mu = (t,\vec x)$ as follows:
    \[
    \tau = \sqrt{-\eta_{\mu\nu}x^\mu x^\nu}, \qquad\quad y^\mu  = \frac{x^\mu}{\tau} = \left(\sqrt{1+\rho^2},y^1,y^2,y^3\right),
    \]
    \[
    \rho = \sqrt{(y^1)^2+(y^2)^2+(y^3)^2}.
    \]
    We use $y^\mu$ to refer to the four vector as defined above and $y^j$ to refer only to its spatial components.

    \item We assume the late time trajectory of a massive particle is given by 
    \begin{equation}
        \label{trajectory}
        \xi^\mu_a(\sigma_a) = U^\mu_a \sigma_a + C_0^{(a)\mu}\ln\sigma_a +\mathcal O(\lambda_\sigma^0),
    \end{equation}
    where $U_a^\mu$ is the particle's asymptotic four velocity such that $m_a U_a^\mu=p^\mu_a$. The parameter $\sigma_a$ represents the $a$th particle's proper time, and the `$\lambda$ order' represents the difference between the exponent of $\ln\sigma$ and the exponent of $\sigma$ in the denominator rather than an order of magnitude:
    \begin{equation}
    \label{DefinitionLambdaOrder}
    \frac{(\ln\sigma)^a}{\sigma^b}\sim \lambda_\sigma^{a-b}.
    \end{equation}
    \item We work in a Cartesian basis, where $\eta = \operatorname{diag}(-1,1,1,1)$, and assume the metric admits the following expression near timelike infinity
    \begin{equation}
        \label{metricAnsatz}
        g_{\mu\nu} = \eta_{\mu\nu} + \sum_{n=0}^\infty h_{\mu\nu}^{(n)}(y^j) \frac{(\ln\tau)^n}{\tau^{n+1}} + \mathcal O(\lambda_\tau^{-2}).
    \end{equation}
    In~\cite{nadai2026logarithmiccorrectionsmassiveparticle}, we motivate this ansatz by showing it comes from the assumption that, together with the trajectory ansatz~\eqref{trajectory}, the metric does not have $\lambda_u^{k\geq 1}$ terms in the $1/r$ sector near null infinity, except for a $\ln u/r$ term, which has vanishing transverse traceless projection. This is consistent with the soft-log tower~\cite{laddha2018logarithmictermssoftexpansion,saha2020proofclassicalsoftgraviton,sahoo2020classicalsubsubleadingsoftphoton}.
    \item The full perturbation is subjected to the harmonic gauge condition, both at $r^{-1}$ and $\lambda_\tau^{-1}$.
    \begin{equation}
       \partial_\mu\left(h^{\mu\nu}-\frac12 \eta^{\mu\nu}h \right) = \mathcal O\left(\frac{1}{r^2},\lambda_\tau^{-3}\right),
    \end{equation}
    with $h=\eta_{\mu\nu}h^{\mu\nu}$.
\end{itemize}

Since the delta function condition sets $\sigma = \mathcal O(\tau)$, notice that the matter energy momentum tensor 
\begin{align}
    T^{\mu\nu}_{matt} = \sum_{a}^N m_a\int_0^\infty \dot\xi_a^\mu(\sigma_a)\dot\xi_a^\nu(\sigma_a)&\delta^{(4)}(x-\xi_a(\sigma_a)){d\sigma_a\over \sqrt{-g}}\nonumber \\
    \label{Tmunu}
    &+ \sum_b^M m_b^\prime\int^0_{-\infty} \dot\xi_b^{\prime\mu}(\sigma_b)\dot\xi_b^{\prime\nu}(\sigma_b)\delta^{(4)}(x-\xi_b'(\sigma_b)){d\sigma_b\over \sqrt{-g}}
\end{align}
must be of order $\lambda_\tau^{-3}$.
\subsection{Superrotations}

The superrotation vector field $Y$ is defined at null infinity as
\begin{equation}
    \label{VecField}
    Y^z = \frac{(z-w)^2}{(\bar z-\bar w)}, \qquad Y^{\bar z} = 0,
\end{equation}
where $(w,\bar w)$ are parameters which, in the context of the soft theorem, are interpreted as the graviton direction. This is expressed in complex angular coordinates $z$ and $\bar z$, which are commonly used to analyze terms at null infinity. In general, to translate a superrotation vector from null infinity to timelike infinity, one must use bulk-to-boundary propagators~\cite{Choi:2024ajz,Campiglia_2015,Campiglia:2015kxa} 
\begin{equation}
    \tilde Y^j = \int G_z^j(y,\hat x)Y^z(\hat x)d^2\hat x,
\end{equation}
where $G_z^j$ is the bulk-to-boundary propagator. However, for this specific vector field~\eqref{VecField}, we can use Eq. (6.40) in~\cite{Choi:2024ajz}\footnote{Strictly speaking, in~\cite{Choi:2024ajz}, $\tilde Y^j$ was written in a polar basis, $(\partial_\rho,\partial_{x^A})$, with $x^A$ being the angular coordinates on the two sphere, while here we are using the $(\partial_{y^1},\partial_{y^2},\partial_{y^3})$ basis, with $y^j = \rho\hat x^j$.}
\begin{equation}
    \tilde Y^j\frac{\partial y^\mu}{\partial y^j}  = \frac{(y\cdot \varepsilon^-)^2}{y\cdot q}q^\mu -( y\cdot \varepsilon^{-})\varepsilon^{-,\mu},
\end{equation}
where
\begin{align}
    q^\mu &= \frac{1}{1+w\bar w}\left(1+w\bar w, w + \bar w, i( \bar w - w), 1 - w\bar  w \right),\\
    \varepsilon^{-,\mu} &= \frac{1}{\sqrt{2}}(w,1,i,-w), \qquad \varepsilon^-_{\mu\nu} = \varepsilon^{-}_\mu\varepsilon^{-}_\nu, 
\end{align}
and express~\eqref{ChargeDefinition} in terms of Cartesian contractions.
\begin{equation}
    \label{ChargeDefinitionCartesian}
    Q_H[\tilde Y] = \int_{\mathcal H_\tau} \tau^4 T_{\mu \nu}y^\mu \left(\frac{(y\cdot \varepsilon^-)^2}{y\cdot q}q^\nu -( y\cdot \varepsilon^{-})\varepsilon^{-,\nu}\right) d^3y,
\end{equation}
with the hyperbolic measure $d^3y = (1+\rho^2)^{-1/2}dy^1dy^2dy^3$. 
\section{Derivation of the Hard-Log Charges}
\label{secHC}

\subsection{What contributes to the Hard Log charge?}

The energy momentum tensor has contributions from matter and gravity:
\begin{equation}
    T_{\mu\nu} = T_{\mu\nu}^{matt}+T_{\mu\nu}^{(h)},
\end{equation}
and the non-linear energy momentum tensor in the harmonic gauge has the following structure~\cite{blanchet2024postnewtoniantheorygravitationalwaves}:
\[T_{\mu\nu}^{(h)}\sim(\partial h)(\partial h)h^\ell, \quad h^{\ell+1}\partial^2 h\qquad \ell\geq 0.\]

Since partial derivatives on the metric always lower the $\lambda_\tau$ order, this means
\[T_{\mu\nu}^{(h)}\sim\mathcal O(\lambda_\tau^{-4}),\]
so we may expand $T_{\mu\nu}^{(h)}$ as
\begin{equation}
    T_{\mu\nu}^{(h)} = \sum_n T_{\mu\nu}^{(h)n}\frac{(\ln\tau)^n}{\tau^{n+4}}+\mathcal O(\lambda_\tau^{-5}).
\end{equation}
This gives the following contribution to the charge at leading $\lambda_\tau$ order:
\begin{equation}
    \label{LeadingChargeExpression}
    \sum_n\frac{(\ln\tau)^n}{\tau^{n}}\int_{\mathcal H_\tau} T_{\mu \nu}^{(h)n} y^\mu \left(\frac{(y\cdot \varepsilon^-)^2}{y\cdot q}q^\nu -( y\cdot \varepsilon^{-})\varepsilon^{-,\nu}\right) d^3y+\mathcal O(\lambda^{-1}_\tau).
\end{equation}
Since we are interested in length scales where $\tau\sim \omega^{-1}$, the non-linear energy momentum tensor generates contributions that behave as
\[\sim \mathcal O(\omega^n(\ln\omega)^n),\]
which are outside the soft-log sector. Therefore, in what follows, we shall use only the matter energy momentum tensor to isolate the leading log charge coefficients\footnote{We note this is a length-scaling argument, not a full proof, and it also depends on the validity of the metric ansatz~\eqref{metricAnsatz}.}. It will turn out to be the case that the expansion in terms of $\sigma_a(\tau)$ will be more closely related to the charge coefficients we are interested in. This is also in accord with our length scales, since $\sigma_a(\tau)\sim\omega^{-1}$ for each particle. We therefore isolate the terms in the charge which behave as 
\begin{equation}
    \frac{(\ln\sigma_a)^n}{\sigma_a^{n-1}}.
\end{equation}
Note that for $n=1$, this term is divergent, while for $n\geq2$, it tends to 0 in the limit of $\tau\rightarrow\infty$. In spite of this, we shall keep every term in the series and identify their coefficients with the expected expression for the hard charge contributions.

\subsection{Computing Hard Log Charges}

We are going to compute the charges at future timelike infinity, so we omit the contributions from incoming particles in~\eqref{Tmunu}, but the analysis at early times is exactly the same. Separating the delta in hyperbolic variables:
\begin{align}
    Q_{H_+}[\tilde Y] = &\sum_{a}^N m_a\tau\int_0^\infty\int_{\mathcal H_\tau} (y\cdot \dot\xi_a)\delta\left(\tau-\sqrt{-(\xi_a(\sigma_a))^2}\right)\delta^{(3)}\left(y^j-\frac{\xi^j_a(\sigma_a)}{\tau}\right)
    \nonumber\\
    \label{chargeBeforeSolving}
    &\left(\frac{(y\cdot \varepsilon^-)^2}{y\cdot q}(\dot\xi_a\cdot q) -( y\cdot \varepsilon^{-})(\dot\xi_a\cdot\varepsilon^{-})\right)
    {d\sigma_a\over \sqrt{-g}}dy^1dy^2dy^3,
\end{align}
where the measure from the delta function cancelled with the measure of $d^3y$ and we've suppressed the argument $\sigma_a$ from $\dot\xi_a$. Solving for the $y$ delta and simplifying the $\sigma_a$ delta function:
\begin{align}
    Q_{H_+}[\tilde Y] = &\sum_{a}^N {m_a\over\tau}\int_0^\infty (\xi_a\cdot \dot\xi_a)\delta\left(\sigma_a-\sigma_a(\tau)\right){\sqrt{-(\xi_a(\sigma_a))^2}\over|\xi_a\cdot\dot\xi_a|}\nonumber\\
    &\left(\frac{(\xi_a\cdot \varepsilon^-)^2}{\xi_a\cdot q}(\dot\xi_a\cdot q) -( \xi_a\cdot \varepsilon^{-})(\dot\xi_a\cdot\varepsilon^{-})\right)
    {d\sigma_a\over \sqrt{-g}}.
\end{align}
Before we solve for the $\sigma_a$, note that the delta condition sets $\sigma_a=\mathcal O(\lambda_\tau)$, as anticipated. We are interested in extracting the leading $\lambda_\sigma^1$ order, so we can set $\dot\xi_a\rightarrow U_a$ and the determinant factor to unity. Performing the $\sigma_a$ integral gives
\begin{align}
    Q^{\log}_{H_+}[\tilde Y] = \sum_{a}^N -m_a
    \left(\frac{(\xi_a\cdot \varepsilon^-)^2}{\xi_a\cdot q}(U_a\cdot q) -( \xi_a\cdot \varepsilon^{-})(U_a\cdot\varepsilon^{-})\right)\Bigg|_{\sigma_a = \sigma_a(\tau)}.
\end{align}
Here $Q^{\log}_{H_+}[\tilde Y]$ refers to the $\lambda_\sigma^1$ piece of $Q_{H_+}[\tilde Y]$. Substituting $\xi_a^\mu = U_a^\mu\sigma_a+C_0^{(a)\mu}\ln\sigma_a+\mathcal O(\lambda_\sigma^0)$ gives the following expression for the charge, in which each proper time is parametrized by the global hyperbolic time according to the delta function in~\eqref{chargeBeforeSolving}:
\begin{align}
    Q^{\log}_{H_+}[\tilde Y] = \sum_{a}^N &m_a\Bigg\{
    \left(\frac{(U_a\cdot \varepsilon^-)^2}{U_a\cdot q}(C_0^a\cdot q) -( C_0^a\cdot \varepsilon^{-})(U_a\cdot\varepsilon^{-})\right)\ln\sigma_a
    \nonumber\\
    \label{ChargePerParticle}
    &+\sum_{n=2}^\infty(-1)^{n-1}\left(\frac{U_a\cdot \varepsilon^-}{U_a\cdot q}(C_0^a\cdot q) -( C_0^a\cdot \varepsilon^{-})\right)^2\left[\frac{C_0^a\cdot q}{U_a\cdot q}\right]^{n-2}\frac{(\ln\sigma_a)^n}{\sigma_a^{n-1}}\Bigg\}
    \Bigg|_{\sigma_a = \sigma_a(\tau)}.
\end{align}
This gives a natural interpretation of the charge related to each particle, but it must be noted that the tail for $n\geq2$ tends to 0 as $\tau\rightarrow\infty$, while the first logarithmic term is divergent. In~\cite{Choi:2024ajz}, the authors introduced a cutoff $\tau = \Lambda^{-1}$ to relate the divergent $n=1$ term to the soft theorems, and since the first term has no multiplicative factors of $\tau$, its leading log is insensitive to any regulator redefinition $\Lambda\rightarrow C\Lambda$. 

Here we are keeping the tail for $n\geq2$, so our results are not independent of the regulator prescription. However, if we assume that $\Lambda$ represents a frequency/energy scale and correct $\Lambda$ by the Doppler shift for each particle
\begin{equation}
    \label{regulatorForSigma}
    \sigma_a \rightarrow \frac{1}{\Lambda(-\dot\xi_a\cdot q)} = \frac{1}{\Lambda(-U_a\cdot q)}+\mathcal O(1),
\end{equation}
keeping only leading logs at each order, we obtain
\begin{align}
    Q^{\log}_{H_+}[\tilde Y] = \sum_{a}^N &\Bigg\{
    \left(\frac{(p_a\cdot \varepsilon^-)^2}{p_a\cdot q}(C_0^a\cdot q) -( C_0^a\cdot \varepsilon^{-})(p_a\cdot\varepsilon^{-})\right)\ln\Lambda^{-1}
    \nonumber\\
    &+\frac{1}{p_a\cdot q}\sum_{n=2}^\infty\left\{\left[(p_a\cdot \varepsilon^-)(C_0^a\cdot q) -( C_0^a\cdot \varepsilon^{-})(p_a\cdot q)\right]^2\left(C_0^a\cdot q\right)^{n-2}\right\}\Lambda^{n-1}(\ln\Lambda^{-1})^n\Bigg\},
\end{align}
and the analysis for early times follows exactly in the same manner\footnote{In this case, we extract the coefficient of $(-\Lambda)^{n-1}(\ln|\Lambda^{-1}|)^n$.}. 

Extracting the log coefficients $Q^{(n)\log}_{H_\pm}$ reproduces known results for $n=1$ and $n=2$~\cite{sahoo2020classicalsubsubleadingsoftphoton,saha2020proofclassicalsoftgraviton}, as well as conjectured results for $n\geq3$~\cite{choi2026longrangeinteractionscelestialcft}. To see this, using the convention $p_{a+N} = -p'_{a}$, let
\begin{align}
    &\tilde K_{gr}^{cl} = -{G\over 2}\sum_{a}^{N+M} \sum_{b\neq a}^{N+M} \frac{2(p_a\cdot p_b)^2-p_a^2p_b^2}{\sqrt{(p_a\cdot p_b)^2-p_a^2p_b^2}}\delta_{\eta_a\eta_b,1},\\
    &J_a^{\mu\nu} = -i(p_a^\mu\partial_{p_a}^\nu-p_a^\nu\partial_{p_a}^\mu).
\end{align}
The first equation corresponds to the classical contribution of Eq. (3.10) from~\cite{choi2026longrangeinteractionscelestialcft}, but without the factor of $i\ln\omega$, while the second represents the angular momentum operator of spinless hard particles. We have introduced the parameter $\eta_a$, which equals $+1$ for outgoing particles and $-1$ for incoming ones. In terms of these quantities~\cite{sahoo2020classicalsubsubleadingsoftphoton,choi2026longrangeinteractionscelestialcft,nadai2026logarithmiccorrectionsmassiveparticle},
\begin{equation}
    \frac{\partial \tilde K_{gr}^{cl}}{\partial p_{a\mu}}=C_0^{(a)\mu}\dots,
\end{equation}
\begin{equation}
    (\varepsilon^-\cdot iJ_a \cdot q)\tilde K_{gr}^{cl} =(p_a\cdot\varepsilon^-)(q\cdot C_0^{a})-(\varepsilon^-\cdot C_0^{a})(p_a\cdot q)\dots
\end{equation}
where the dots represent possible $\mathcal O(G^2)$ corrections. Rewriting the charge in terms of these quantities, we obtain 
\begin{equation}
    \label{FinalChargeWithKandJ1}
    Q_{H_+}^{(1)\log}-Q_{H_-}^{(1)\log} = \sum_{a}^{N+M}\frac{p_a\cdot \varepsilon^-}{p_a\cdot q}\left[(\varepsilon^-\cdot iJ_a \cdot q)\tilde K_{gr}^{cl}\right],
\end{equation}
\begin{equation}
    \label{FinalChargeWithKandJgeq2}
    Q_{H_+}^{(n)\log}-Q_{H_-}^{(n)\log} = \sum_{a}^{N+M}\frac{1}{p_a\cdot q}\left[(\varepsilon^-\cdot iJ_a \cdot q)\tilde K_{gr}^{cl}\right]^2\left(q\cdot \partial_{p_a}\tilde K_{gr}^{cl}\right)^{n-2}\dots, \qquad n\geq2. 
\end{equation}
And expressions~\eqref{FinalChargeWithKandJ1} and~\eqref{FinalChargeWithKandJgeq2} reproduce the symmetry related coefficients in the soft expansion, up to an overall $n$-dependent factor~\cite{choi2026longrangeinteractionscelestialcft}. There are no dots in the first equation since it was shown in~\cite{Choi:2024ajz} that the first logarithmic charge receives no corrections from higher orders in $G$. This has not yet been fully established for the $n\geq2$ terms, where the dots denote possible corrections at order $G^{n+1}$. 

\section{Discussion and Conclusion} 
\label{secDisc}

We have extracted the logarithmic tail at leading $\lambda_\sigma$ order from the standard expression for diffeomorphism charges at timelike infinity and shown that the resulting coefficients are closely related to the soft-log coefficients $S_n^{\log}$. Indeed, comparison with established and conjectured results~\cite{choi2026longrangeinteractionscelestialcft,sahoo2020classicalsubsubleadingsoftphoton,karan2026allordersclassicalsoftgraviton} gives
\begin{equation}
    \label{RelationWithSoft}
    S_n^{\log}\equiv \frac{\kappa}{2}{i^{n}\over n!}\left(Q_{H_+}^{(n)\log}-Q_{H_-}^{(n)\log}\right),
\end{equation}
where $\kappa = \sqrt{32\pi G}$. Here the `$\equiv$' refers to the drag-free sector modulo
polynomials in the graviton direction.

To accomplish this, we needed to insert by hand a cutoff for each particle~\eqref{regulatorForSigma}. However, this prescription was not implied by our equations. In fact, expressing~\eqref{regulatorForSigma} as a prescription over the global hyperbolic time $\tau$ gives
\begin{equation}
    \tau = \sqrt{\left(\frac{1}{\Lambda(-U_a\cdot q)}\right)^2 - 2\frac{(U_a\cdot C_0^a)}{\Lambda(-U_a\cdot q)}\ln \Lambda^{-1} - (C_0^a)^2(\ln \Lambda^{-1})^2} + \mathcal O(1).
\end{equation}
This is in conflict with the definition of the charge~\eqref{ChargeDefinition}, which is evaluated at the same hyperbolic time $\tau$ for every particle. Moreover, it is not clear how exactly to interpret the cutoff prescription. It seems tempting to assume each particle emits gravitational wave signals, and after fixing a \textit{detected frequency} $\Lambda$, we extract the \textit{emitted frequency} $\Lambda(-\dot\xi_a\cdot q)$ for each particle in the hard charge. However, the hard charge contribution considered here should represent the contributions of matter particles and not gravitons. Therefore it is unclear how a Doppler shift should emerge in this context.

To illustrate the sensitivity of our results to the regulator prescription, consider an alternative
prescription in which we impose a common retarded time cutoff $-\xi_a\cdot q=u_0$ with $u_0=\Lambda^{-1}$. Although this agrees with~\eqref{regulatorForSigma} at leading order in $\sigma_a$, the logarithmic corrections to the trajectories lead to substantially different results. Indeed, resumming the series in~\eqref{ChargePerParticle}, we obtain
\begin{align}
    &\sum_{n=2}^{\infty}(-1)^{n-1}
    \left(\frac{C_0^a\cdot q}{U_a\cdot q}\right)^{n-2}
    \frac{(\ln\sigma_a)^n}{\sigma_a^{n-1}}
    \nonumber\\
    &\qquad =
    -\frac{(U_a\cdot q)(\ln\sigma_a)^2}
    {\xi_a\cdot q}
    =\Lambda(U_a\cdot q)(\ln\sigma_a)^2,
\end{align}
where the equalities hold at $\lambda_\sigma^1$. Since $\ln\sigma_a=\ln\Lambda^{-1}+\mathcal O(\lambda^0)$, this prescription leaves the first two logarithmic coefficients unchanged while eliminating all higher logarithmic coefficients in the matter contribution considered here.

We do not resolve these issues here, but we consider it interesting that the structures present in the conjectured claims can be recovered from the simple analysis presented in this letter. Furthermore, we note that only the first logarithmic correction was necessary for our results, much like in the analysis presented in~\cite{fontaine2026allorderlogarithmictailsgravitational}.
Our results supply an interesting perspective on how each particle contributes to the hard charge at each logarithmic order in a completely classical setup. It is our hope that future research in this direction may answer the questions this paper has left open.

\section*{Acknowledgments}

I would like to thank Alberto Saa for useful discussions and feedback on this draft. This study was financed in part by the Coordenação de Aperfeiçoamento de Pessoal de Nível Superior - Brasil (CAPES) - Finance Code 001.

\bibliographystyle{JHEP}
\bibliography{refs}
\end{document}